\documentclass[letterpaper]{article} % DO NOT CHANGE THIS
\usepackage[preprint]{aaai2027}  % DO NOT CHANGE THIS
\usepackage[hyphens]{url}  % DO NOT CHANGE THIS
\usepackage{graphicx} % DO NOT CHANGE THIS
\usepackage{natbib}  % DO NOT CHANGE THIS AND DO NOT ADD ANY OPTIONS TO IT
\usepackage{caption} % DO NOT CHANGE THIS AND DO NOT ADD ANY OPTIONS TO IT
\usepackage{algorithm}
\usepackage{algorithmic}

\usepackage{newfloat}
\usepackage{listings}
\DeclareCaptionStyle{ruled}{labelfont=normalfont,labelsep=colon,strut=off} % DO NOT CHANGE THIS
\floatstyle{ruled}
\newfloat{listing}{tb}{lst}{}
\floatname{listing}{Listing}

\usepackage{booktabs}

\usepackage{amsmath}
\usepackage{amssymb}
\usepackage{multirow}

\providecommand{\NA}{N/A}
\providecommand{\best}[1]{\textbf{#1}}
\providecommand{\second}[1]{\underline{#1}}

\title{Residual Proposal Pursuit for Pre-Semantic Auditory Object Individuation of Music Mixtures}

\author{
    Zhenghao Hua\textsuperscript{1},
    Mengqi Zhang\textsuperscript{1},
    Zhumin Chen\textsuperscript{1,2},
    Pengjie Ren\textsuperscript{1}\thanks{Corresponding author.}
}

\affiliations{
    \textsuperscript{1}School of Computer Science and Technology, Shandong University, Qingdao, China\\
    \textsuperscript{2}School of Artificial Intelligence, Shandong University, Jinan, China\\
    zhenghao.hua@mail.sdu.edu.cn,
    \{mengqi.zhang, chenzhumin, renpengjie\}@sdu.edu.cn
}

\begin{document}

\maketitle

\begin{abstract}
Music source separation is commonly formulated as conditioned extraction, where descriptions or aligned references specify what to be recovered. This paradigm is powerful, but leaves a fundamental problem: how should a scene be organized before any of its components is named or described? We study this as pre-semantic auditory object individuation, the formation of coherent sound-producing units in a mixture before semantic binding. We introduce TriP, a \textbf{Tri-stage Perceive-Propose-Pick} framework that realizes residual proposal pursuit. At each recursive iteration of TriP, \textbf{Perceive} encodes the current mixture residual as scene, \textbf{Propose} forms an overcomplete bank of candidate feature representations, \textbf{Pick} selects one dominant proposal by explanatory utility and then updates residual for next TriP cycle. Finally, the model produces a variable-cardinality set of extracted auditory objects. This delayed-commitment design separates proposal recall from object commitment, and candidates are retained according to their marginal ability to explain unresolved structure. The resulting auditory objects combine decoded audio with object representations, enabling later semantic readout. Training procedure exploits decomposition-level supervision from multitrack data without semantic channel labels or inference-time target specification. Experiments on separation capability and unseen-composition extraction, demonstrate the accuracy and generalization ability of our approach under auditory object individuation.
\end{abstract}

\section{Introduction}

\begin{figure}[t]
    \centering
    \includegraphics[width=0.95\columnwidth]{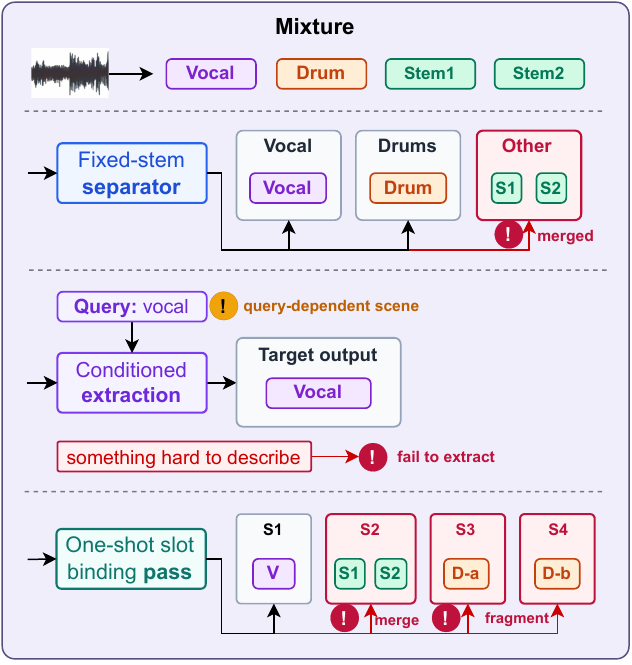}
    \caption{Output formation in conventional paradigms. Fixed-stem and conditioned systems inherit output identity from a label space or an external query, while one-shot slot systems bind all content in a single pass.}\label{fig1}
\end{figure}

Most music source separation (MSS) systems assign output identities before determining which auditory objects are present (Fig.~\ref{fig1}). Fixed-stem models learn predefined channels such as vocals, drums, bass, and accompaniment from ontology-aligned tracks~\cite{stoter2018sisec,stoter2019openunmix,rouard2023htdemucs,lu2024bsroformer,tong2024scnet}. Extending these channels requires further labeled data, while concurrent sources mapped to one stem remain merged, preventing instance-level persistence. Target-conditioned separations use text, visual, or multimodal clues to specify a source~\cite{liu2022lass,liu2025audiosep,cheng2025omnisep,shi2025samaudio,wang2026use}, but require the target to be accessible before or during decomposition and therefore do not determine which sources constitute the scene. Object-centric models remove semantic channels but commonly bind the mixture to a fixed slot set in one pass~\cite{locatello2020slot,reddy2023audioslots,gha2023musicslots,lee2025deepasa}, which can merge, fragment, or duplicate overlapping sources.

These paradigms share a common limitation: output commitment is controlled by a predefined ontology, an external access condition, or a one-shot latent allocation before ambiguity in the scene has been progressively resolved, leading to unstable identity, cardinality errors, fragmentation, and duplication. Auditory scene analysis instead organizes acoustic evidence into coherent sources before higher-level interpretation~\cite{bregman1990auditory}. We therefore formulate \textbf{pre-semantic auditory object individuation}: given only a mixture, recover an unordered, variable-cardinality set of coherent sound-producing units before semantic or reference information is supplied. Here pre-semantic characterizes the inference interface and output indexing: no name, aligned reference, or query determines which output is emitted. It does not assert that the source boundaries provided by multitrack recordings constitute the unique perceptual organization of a scene.

We address the resulting design requirements with TriP, a tri-stage \textbf{Perceive-Propose-Pick} framework for residual proposal pursuit. First, \textbf{Perceive} represents the current residual, so the scene state is defined by unresolved acoustic evidence instead of a closed label ontology. Second, \textbf{Propose} constructs an overcomplete bank of transient hypotheses, preserving candidate recall without forcing every hypothesis to become a final object. Third, \textbf{Pick} ranks decoded consequences, accepts at most one useful candidate, and then associates the accepted increment with a new or existing object before subtraction. Re-forming the bank after every accepted subtraction allows ambiguous hypotheses to change as masking sources disappear. Committed-object context, novelty, and a no-op comparator control duplication, refinement and cardinality.

We evaluate TriP under an operational object-set protocol derived from multitrack music data. The protocol measures one-to-one recovery, coverage, purity, fragmentation, duplication, count error, and matched signal quality. The main results show that TriP reaches 0.848 Object F1 and 0.750 Count MAE on Slakh, and that fresh residual-conditioned re-proposal improves Object F1 by 13.1 percentage points over recursive selection from a fixed proposal bank. Our contributions can be summarized as follows:
\begin{itemize}
    \item We identify the dependence of existing separation paradigms on predefined labels, target access, or premature one-shot binding, and formalize pre-semantic auditory object individuation as query-free, variable-cardinality scene organization under an explicit operational decomposition condition.
    \item We introduce residual proposal pursuit and instantiate it as TriP. Its Perceive, Propose, and Pick stages respectively provide residual-conditioned scene evidence, overcomplete transient hypotheses, and consequence-aware recursive commitment with explicit stopping.
    \item We establish an object-set evaluation that separates recovery from overproduction and show that TriP improves object-set accuracy and cardinality estimation.
\end{itemize}

\section{Related Work}

\paragraph{Fixed-ontology and universal source separation.}
Conventional MSS estimates a predefined set of stems. Open-Unmix, HTDemucs, Band-Split RNN, BS-RoFormer, and related systems achieve strong waveform reconstruction under category-aligned supervision~\cite{stoter2019openunmix,rouard2023htdemucs,luo2023bsrnn,lu2024bsroformer}. Their output identity, however, is specified by the training ontology, so concurrent instances assigned to the same stem are not required to remain individually persistent. Universal separation broadens the source domain, while FUSS and MixIT reduce dependence on a narrow class vocabulary or isolated-source supervision~\cite{kavalerov2019universal,wisdom2021fuss,wisdom2020mixit}. Reconstruction objectives alone nevertheless do not determine when two concurrent components should be represented as distinct objects, nor do they prevent several outputs from redundantly explaining the same component.

\paragraph{Conditioned extraction and semantic access.}
LASS and AudioSep extract sources described by language~\cite{liu2022lass,liu2025audiosep}, OmniSep accepts textual, audio, visual, and composed multimodal queries~\cite{cheng2025omnisep}, and USE combines autonomous separation with clue-conditioned extraction~\cite{wang2026use}. These systems expand the accessible vocabulary, but the condition participates in deciding what the system emits. Estimates obtained under different conditions are not required to form a complete, mutually consistent scene decomposition. Audio-language models such as CLAP and CLaMP3 support semantic comparison after an audio unit is available~\cite{elizalde2023clap,wu2025clamp3}, but they do not by themselves individuate that unit from an unresolved mixture.

\paragraph{Object-centric binding and recursive inference.}
Slot Attention and its audio adaptations represent scenes with exchangeable latent variables~\cite{locatello2020slot,reddy2023audioslots,gha2023musicslots,lee2025deepasa}. They remove fixed semantic channels, but candidate generation and final binding are commonly coupled: each slot is both a hypothesis and an output. Matching pursuit instead selects candidate components sequentially according to how well they explain the current residual~\cite{mallat1993matchingpursuit}, and recursive speech-separation methods progressively extract an unknown number of speakers~\cite{takahashi2019recursive,nachmani2020unknown}. These recursive methods update the residual, but typically commit directly to one estimate at each step. TriP combines the advantages of both views: it compares an overcomplete learned proposal bank, commits only one decoded consequence, and regenerates all provisional hypotheses after the physical residual changes.

% Preliminaries ====================================================================================
\section{Preliminaries}

\begin{figure*}[t]
    \centering
    \includegraphics[width=0.8\textwidth]{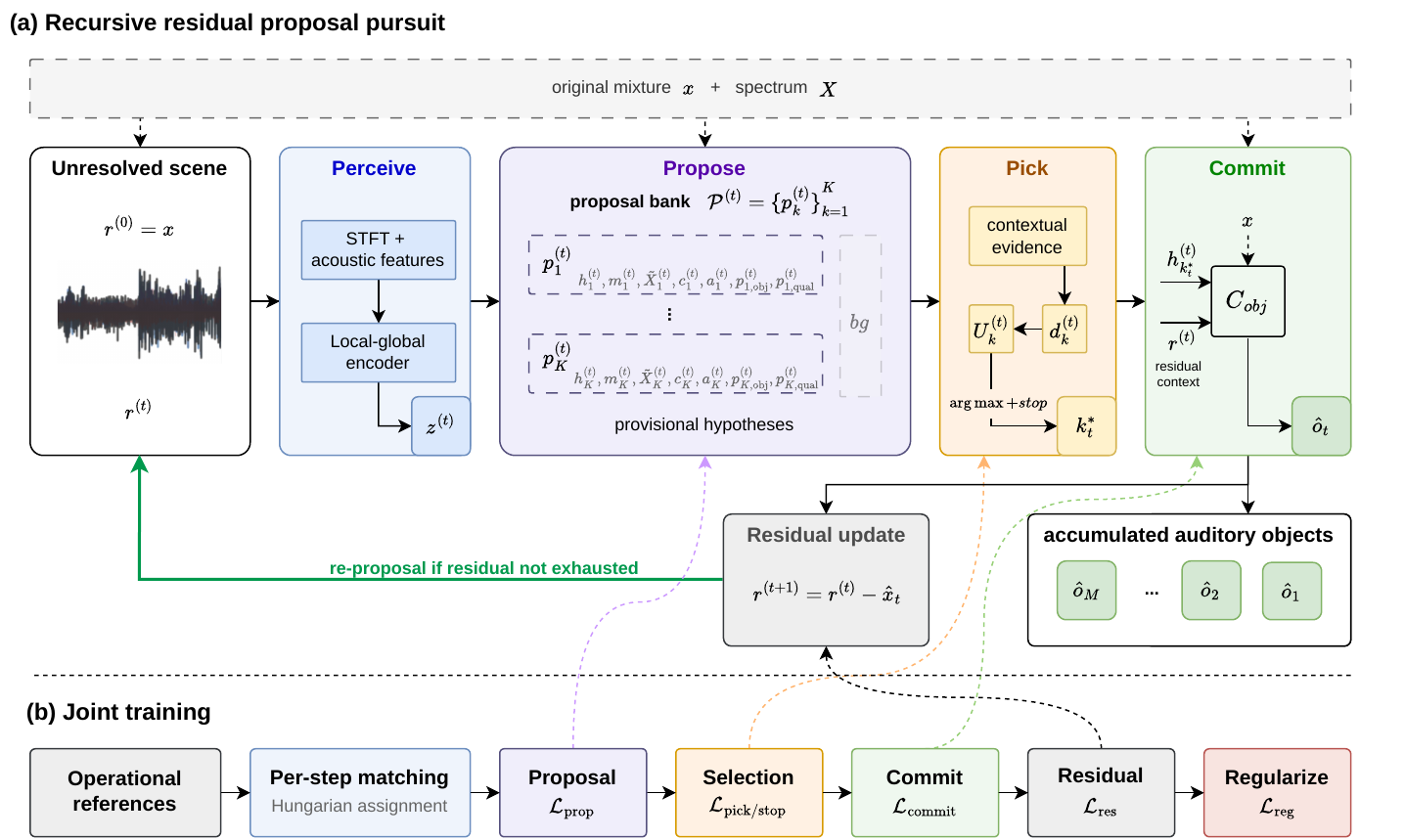}
    \caption{TriP architecture and training. (a) Perceive encodes the current residual. Propose forms and decodes an overcomplete candidate bank. Pick scores decoded consequences, commits one candidate, and updates the residual before the entire bank is regenerated. (b) Training uses step-wise permutation-invariant assignment and complementary objectives for physical reconstruction, ownership, set consistency, proposal relations, utility, and ranking. Each component is tied to a specific failure mode: semantic dependence, premature binding, or incoherent recursive commitment.}
    \label{fig2}
\end{figure*}

\subsection{Task Definition}

We consider a monaural mixture
\begin{equation}
    x=\sum_{j=1}^{N} y_j,
    \qquad x,y_j\in\mathbb{R}^{L},
    \label{eq:mixture}
\end{equation}
where $y_j$ is the gain-rendered waveform of an operational reference object, $N$ is the number of reference objects, and $L$ is the waveform length. Each active source track in the multitrack data defines one operational reference object and remains distinct from other tracks, including those with the same instrument identity. This construction provides decomposition-level waveform supervision and reproducible evaluation units, but these units are not claimed to constitute a unique perceptual ground truth. The task is pre-semantic at the model: instrument names, source classes, reference waveforms, and target queries are not supplied as inference-time conditions or output indices.

Given only $x$, the model predicts an unordered set
\begin{equation}
    \widehat{\mathcal O}(x)=\{\hat x_1,\ldots,\hat x_{\hat N}\}
    \label{eq:object-set}
\end{equation}
with data-dependent cardinality $\hat N$, together with a terminal residual. Each accepted waveform is also accompanied internally by a compact object state used by subsequent Pick decisions, the formal task and the reported separation metrics are defined on the decoded waveform set. A valid solution must decide what acoustic component to extract, whether it starts a new object or refines an existing one, and when no further object should be committed. This differs from fixed-stem separation, where $\hat N$ and output identity are predefined, and from conditioned extraction, where a query supplies the desired object.

\subsection{Recursive Physical and Object States}

TriP separates the physical state of the unresolved waveform from the object state of accepted outputs. The physical recursion is
\begin{equation}
    r^{(0)}=x,
    \qquad r^{(t+1)}=r^{(t)}-\hat d_t,
    \label{eq:residual-update}
\end{equation}
where $\hat d_t$ is the accepted waveform increment. The residual is the only dense signal state propagated to the next turn. Encoder features, proposals, masks, and utility logits are discarded and recomputed, preventing a provisional early hypothesis from becoming a permanent slot assignment after the acoustic evidence changes.

The accepted ownership action is either $\mathsf{new}$ or $\mathsf{refine}(i)$:
\begin{equation}
\begin{aligned}
    \widehat{\mathcal O}_{t+1}
        &=\widehat{\mathcal O}_{t}\cup\{\hat d_t\},
        &&a_t=\mathsf{new},\\
    \hat x_i&\leftarrow \hat x_i+\hat d_t,
        &&a_t=\mathsf{refine}(i).
\end{aligned}
\label{eq:object-update}
\end{equation}
Both actions perform the same physical subtraction and differ only in ownership. Telescoping Eq.~\eqref{eq:residual-update} gives
\begin{equation}
    x=\sum_{i=1}^{|\widehat{\mathcal O}_{T}|}\hat x_i+r^{(T)}
    \label{eq:conservation}
\end{equation}
up to numerical precision. This is a waveform-accounting constraint that every accepted decision must correspond to an explicit change in the residual. It does not by itself guarantee that the resulting boundaries are perceptually unique or that each decoded waveform is clean.

% TriP =============================================================================================
\section{TriP: Residual Proposal Pursuit}

\begin{algorithm}[!t]
\caption{TriP inference by residual proposal pursuit.}
\label{alg:trip-inference}
\textbf{Require}: Mixture $x$, proposal count $K$, energy floor $\eta$, turn cap $T_{\max}$\\
\textbf{Ensure}: Object set $\widehat{\mathcal O}_{T}$ and terminal residual $r^{(T)}$\\
\begin{algorithmic}[1]
\STATE Compute the fixed amplitude chart $\gamma_0$ using
Eq.~\eqref{eq:fixed-chart}
\STATE $r^{(0)}\leftarrow x$,
$\widehat{\mathcal O}_{0}\leftarrow\varnothing$,
$\mathcal S_{0}\leftarrow\varnothing$, and $T\leftarrow 0$
\FOR{$t=0,\ldots,T_{\max}-1$}
    \STATE $\mathcal B_t\leftarrow
    \mathsf{Propose}_{\theta}
    \bigl(\mathsf{Perceive}_{\theta}(r^{(t)})\bigr)$
    \STATE $m^{(t)}\leftarrow\operatorname{Pool}(\mathcal S_t)$

    \FOR{$k=1,\ldots,K$}
        \STATE Compute consequence features $\phi_{t,k}$
        from $\widehat{\bar d}_{t,k}$, $\bar r^{(t)}$
        \STATE Compute novelty $\nu_{t,k}$ relative to
        $\mathcal S_t$
        \STATE Compute $u_{t,k}$ using Eq.~\eqref{eq:utility}
    \ENDFOR

    \STATE $k_t\leftarrow\arg\max_{k}u_{t,k}$

    \IF{$u_{t,k_t}\leq 0$}
        \STATE $T\leftarrow t$
        \STATE \textbf{break}
    \ENDIF

    \STATE Compute $\Delta E_t$ using
    Eq.~\eqref{eq:energy-floor}

    \IF{$\widehat d_{t,k_t}$ is non-finite or zero,
    or $\Delta E_t\leq\eta$}
        \STATE $T\leftarrow t$
        \STATE \textbf{break}
    \ENDIF

    \IF{$\widehat{\mathcal O}_{t}=\varnothing$}
        \STATE $a_t\leftarrow\mathsf{new}$
    \ELSE
        \STATE Compute $i_t$ and $q_{t,i_t}$ using
        Eq.~\eqref{eq:association}
        \IF{$q_{t,i_t}>\tfrac{1}{2}$}
            \STATE $a_t\leftarrow\mathsf{refine}(i_t)$
        \ELSE
            \STATE $a_t\leftarrow\mathsf{new}$
        \ENDIF
    \ENDIF

    \STATE Update $\widehat{\mathcal O}_{t+1}$ using
    Eq.~\eqref{eq:object-update}
    \STATE Update committed memory $\mathcal S_{t+1}$
    according to $a_t$
    \STATE $r^{(t+1)}\leftarrow
    r^{(t)}-\widehat d_{t,k_t}$
    \STATE $T\leftarrow t+1$
\ENDFOR
\STATE \textbf{return}
$\widehat{\mathcal O}_{T}$ and $r^{(T)}$
\end{algorithmic}
\end{algorithm}

TriP realizes each recursive turn through three modules (Fig.~\ref{fig2}). \textbf{Perceive} constructs a scene representation from unresolved evidence. \textbf{Propose} converts that representation into an overcomplete bank of transient decoded hypotheses. \textbf{Pick} evaluates which candidate most usefully explains the current residual without duplicating committed objects, then accepts one candidate or stops. Parameters are shared across turns, while the residual and an unordered committed-object memory provide turn-specific state.

The central recursion is
\begin{equation}
\begin{aligned}
    \mathcal B_t
      &=\mathsf{Propose}_{\theta}
        \!\left(\mathsf{Perceive}_{\theta}(r^{(t)})\right),\\
    a_t&=\mathsf{Pick}_{\theta}(\mathcal B_t,\mathcal S_t),\\
    r^{(t+1)}&=r^{(t)}-\hat d(a_t),
\end{aligned}
\label{eq:trip-cycle}
\end{equation}
where $\mathcal B_t$ is the transient decoded bank, $\mathcal S_t$ is committed-object memory, and $a_t$ is either a new-object action, a refinement action, or stop. Stop leaves the residual unchanged and terminates recursion. After every accepted subtraction, the next turn recomputes both representation and candidate content from $r^{(t+1)}$ rather than merely rescoring the original bank.

\subsection{Perceive: Representing Only Unresolved Evidence}

Renormalizing every residual independently would make a weak late component appear as energetic as the original mixture and obscure stopping. TriP therefore establishes one amplitude chart from the initial mixture and retains it across turns. For valid waveform samples $\Omega$,
\begin{equation}
\begin{aligned}
    \gamma_0
    &=\left[\max\left\{\epsilon_{\mathrm{norm}}^2,
      \frac{1}{|\Omega|}\sum_{n\in\Omega}x_n^2\right\}\right]^{1/2},\\
    \bar r^{(t)}&=r^{(t)}/\gamma_0,
\end{aligned}
\label{eq:fixed-chart}
\end{equation}
where $\epsilon_{\mathrm{norm}}=10^{-8}$. The same $\gamma_0$ normalizes training references and decoded increments, so residual energy remains comparable across turns.

Let $\kappa=\sum_nw_n^2$ be the squared analysis-window energy. Perceive computes
\begin{equation}
\begin{aligned}
    R^{(t)}&=\operatorname{STFT}(\bar r^{(t)}),\\
    C^{(t)}&=\operatorname{stack}\!\Bigl(
      \Re R^{(t)}/\sqrt\kappa,\\
      &\qquad \Im R^{(t)}/\sqrt\kappa,
      \log(1+|R^{(t)}|/\sqrt\kappa)\Bigr),\\
    H^{(t)}&=E_\theta(C^{(t)}),\\
    s^{(t)}&=\frac{1}{F'T'}\sum_{f,\tau}H_{f,\tau}^{(t)}.
\end{aligned}
\label{eq:perceive}
\end{equation}
$H^{(t)}$ preserves localized spectrotemporal evidence, $s^{(t)}$ summarizes the unresolved scene, and $R^{(t)}$ remains the audio carrier for all candidates in the turn. Because these quantities are recomputed from the physical residual, they are not indexed by a semantic stem.

\subsection{Propose: Maintaining Recall before Commitment}

One-shot binding forces candidate discovery and final allocation to share the same limited variables. TriP instead generates more hypotheses than it accepts at a turn, preserving ambiguous alternatives until Pick evaluates their decoded consequences. Starting from $K$ learned queries,
\begin{equation}
\begin{aligned}
    P_0&=[q_1,\ldots,q_K]^\top,\\
    Z^{(t)}&=Q_\theta\!\left(P_0,\operatorname{vec}(H^{(t)})\right)
      =[z_1^{(t)},\ldots,z_K^{(t)}]^\top.
\end{aligned}
\label{eq:proposal-bank}
\end{equation}
Only one proposal can be committed at a turn, so $K$ controls hypothesis recall rather than output cardinality. Each $z_k^{(t)}$ is a transient acoustic condition rather than a persistent source slot, and the bank is discarded after a commitment.

A shared conditional U-Net decodes each proposal through feature-wise affine conditioning:
\begin{equation}
\begin{aligned}
    (A_{t,k},B_{t,k})&=D_\theta(H^{(t)},C^{(t)},z_k^{(t)}),\\
    \widehat M_{t,k}&=m_{\max}\!\left(\tanh A_{t,k}
       +\mathrm{i}\tanh B_{t,k}\right),\\
    \widehat{\bar d}_{t,k}&=\operatorname{iSTFT}
       (\widehat M_{t,k}\odot R^{(t)}),\\
    \widehat d_{t,k}&=\gamma_0\widehat{\bar d}_{t,k}.
\end{aligned}
\label{eq:candidate-waveform}
\end{equation}
The mask is bounded component-wise in its real and imaginary coordinates. Decoding before selection is deliberate: Pick scores the acoustic consequence of removing a candidate without relying only on a latent similarity.

\subsection{Pick: Consequence-Aware Commitment and Stopping}

High proposal recall alone can lead to severe overproduction, Pick has two distinct subdecisions to avoid this: A learned utility ranks candidates and determines whether any candidate should be accepted. A deterministic association rule then assigns an accepted increment to a new or existing object. This distinction makes explicit which part of commitment is learned and which part is an operational ownership rule.

For normalized candidate $\widehat{\bar d}_{t,k}$, let $\mathcal E(v)=L^{-1}\sum_n v_n^2$. We compute
\begin{equation}
\begin{aligned}
    p_{t,k}&=\langle\widehat{\bar d}_{t,k},\bar r^{(t)}\rangle,
    &e_t&=\mathcal E(\bar r^{(t)})+\epsilon,\\
    \alpha_{t,k}&=\frac{p_{t,k}}{\|\bar r^{(t)}\|_2^2+\epsilon},
    &\rho_{t,k}^{\mathrm{out}}&=\sqrt{\frac{\mathcal E(\widehat{\bar d}_{t,k})}{e_t}},\\
    \rho_{t,k}^{\mathrm{rest}}&=\sqrt{\frac{\mathcal E(\bar r^{(t)}-\widehat{\bar d}_{t,k})}{e_t}},
    &c_{t,k}&=\frac{p_{t,k}}
      {\|\widehat{\bar d}_{t,k}\|_2\|\bar r^{(t)}\|_2+\epsilon}.
\end{aligned}
\label{eq:consequence-primitives}
\end{equation}
The consequence vector $\phi_{t,k}$ concatenates these quantities, log-transformed energy ratios, and residual energy. It describes residual alignment, candidate scale, and the state that would remain after subtraction.

Let
\begin{equation}
\begin{aligned}
    m^{(t)}&=\operatorname{Pool}(\mathcal S_t),\\
    \nu_{t,k}&=\operatorname{Novelty}
      (z_k^{(t)},\widehat{\bar d}_{t,k},\mathcal S_t),\\
    u_{t,k}&=f_{\mathrm{util}}\!\left(
      z_k^{(t)},s^{(t)},\phi_{t,k},m^{(t)},\nu_{t,k}\right),
\end{aligned}
\label{eq:utility}
\end{equation}
where $\operatorname{Pool}$ and $\operatorname{Novelty}$ denote the implementation's permutation-compatible committed-set summary and candidate-to-set comparison, and their state construction is specified in the supplementary material. An implicit no-op comparator has fixed utility zero. Thus, $k_t=\arg\max_k u_{t,k}$ is eligible only when $u_{t,k_t}>0$.

A nonlearned physical check rejects numerically non-zero but negligible candidates:
\begin{equation}
    \Delta E_t=
    \frac{\mathcal E(\bar r^{(t)})-
      \mathcal E(\bar r^{(t)}-\widehat{\bar d}_{t,k_t})}
    {\mathcal E(\bar r^{(t)})+\epsilon}>\eta.
    \label{eq:energy-floor}
\end{equation}
Finite and non-zero waveform checks are also applied. The utility boundary estimates marginal usefulness, whereas the energy floor enforces a minimum physical effect.

For an accepted increment, ownership is determined by its projection onto each committed waveform:
\begin{equation}
\begin{aligned}
    q_{t,i}&=
      \frac{\left\|\frac{\langle\widehat d_{t,k_t},\hat x_i\rangle}
      {\|\hat x_i\|_2^2+\epsilon}\hat x_i\right\|_2^2}
      {\|\widehat d_{t,k_t}\|_2^2+\epsilon},
    &i_t&=\arg\max_i q_{t,i},\\
    a_t&=\begin{cases}
       \mathsf{refine}(i_t),&q_{t,i_t}>\tfrac12,\\
       \mathsf{new},&\text{otherwise}.
    \end{cases}
\end{aligned}
\label{eq:association}
\end{equation}
If no object exists, the action is $\mathsf{new}$. The fixed threshold is an operational association criterion. Action diagnostics and threshold sensitivity are reported in the supplementary material. TriP stops when the best utility is non-positive, the physical check fails, or an inference cap is reached. Re-entering Perceive after every accepted action lets masked evidence emerge and obsolete hypotheses disappear.

Algorithm~\ref{alg:trip-inference} summarizes the complete
inference procedure, including residual-conditioned re-proposal,
learned stopping, and deterministic object association.

% Training =========================================================================================
\section{Training}

TriP is trained from multitrack decompositions, but the supervision specifies waveform ownership rather than a semantic output channel. Training must teach three behaviors jointly: proposals should contain separable objects, Pick should rank proposals by their marginal value to the current residual, and recursive actions should produce a compact, nonredundant set. We therefore combine step-wise injective assignment, object-structure regularization, and utility supervision.

\subsection{Step-Wise Assignment and Physical Reconstruction}

All waveforms use the fixed chart in Eq.~\eqref{eq:fixed-chart}. For normalized waveforms $a,b$, spectra $A,B$, and valid samples $\Omega$, the scale-sensitive physical cost is
\begin{equation}
\begin{aligned}
 C_{\mathrm{phys}}(a,b)
 =&\frac{1}{|\Omega|}\sum_{n\in\Omega}|a_n-b_n|\\
 &+\log\!\left(1+\frac{1}{|\Omega|}
   \sum_{n\in\Omega}(a_n-b_n)^2\right)\\
 &+\log\!\left(1+
 \frac{\sum_{f,\tau}|A_{f,\tau}-B_{f,\tau}|^2}
 {\kappa F T_{\mathrm{fr}}}\right).
\end{aligned}
\label{eq:physical-cost}
\end{equation}
Unlike a scale-invariant objective, this cost preserves the gain required for physically meaningful subtraction, a shape-correct but mis-scaled candidate can corrupt all later residual states.

Let $\mathcal U_t$ be the unresolved training references and $\bar y_j=y_j/\gamma_0$. The assignment cost compares both an emitted waveform and the residual it leaves:
\begin{equation}
\begin{aligned}
 C_{t,kj}&=C_{\mathrm{phys}}(\widehat{\bar d}_{t,k},\bar y_j)\\
 &\quad+\lambda_{\mathrm{rest}}C_{\mathrm{phys}}
 (\bar r^{(t)}-\widehat{\bar d}_{t,k},\bar r^{(t)}-\bar y_j),\\
 B_{t,j}&=C_{\mathrm{phys}}(0,\bar y_j)\\
 &\quad+\lambda_{\mathrm{rest}}C_{\mathrm{phys}}
 (\bar r^{(t)},\bar r^{(t)}-\bar y_j),\\
 G_{t,kj}&=B_{t,j}-C_{t,kj},\qquad \lambda_{\mathrm{rest}}=1.
\end{aligned}
\label{eq:object-rest-cost}
\end{equation}
Positive $G_{t,kj}$ means that candidate $k$ explains reference $j$ better than no action, considering extracted and remaining audio.

All $K$ candidates are first decoded on a detached branch. Hungarian assignment gives an injective mapping from unresolved references to proposal rows, after which a bounded matched subset is re-decoded with gradients:
\begin{equation}
\begin{aligned}
 \pi_t^*&=\arg\min_{\pi\in\mathfrak I_t}
 \sum_{j\in\operatorname{dom}(\pi)}C_{t,\pi(j),j},\\
 \mathcal H_t&=\{(\pi_t^*(j),j):j\in\operatorname{dom}(\pi_t^*)\},\\
 \mathcal L_{\mathrm{sep}}^{(t)}&=
 \frac{1}{|\mathcal A_t|}\sum_{(k,j)\in\mathcal A_t}C_{t,kj},
 \quad \mathcal A_t\subseteq\mathcal H_t.
\end{aligned}
\label{eq:assignment-loss}
\end{equation}
Injectivity discourages multiple rows from collapsing onto the same source and gives the bank a direct recall objective.

\subsection{Object Ownership and Set Structure}

Physical reconstruction alone does not ensure one-object ownership. For each assigned pair, $\mathcal L_{\mathrm{own}}^{(t)}$ penalizes predicted time-frequency energy outside the matched reference's peak-normalized support. The set consistency term $\mathcal L_{\mathrm{cons}}^{(t)}$ applies $C_{\mathrm{phys}}$ to the sum of assigned candidates and the sum of their references. The relation term $\mathcal L_{\mathrm{rel}}^{(t)}$ matches pairwise waveform differences, preserving distinctions that a sum-only constraint cannot identify. Exact normalizations and empty-set conventions are given in the supplementary material.

\subsection{Utility Learning and Recursive Rollout}

Utility is supervised by marginal explanatory gain rather than embedding similarity. The existence and ranking targets are
\begin{equation}
\begin{aligned}
 e_{t,k}^*&=\mathbf 1\!\left[\max_{j\in\mathcal U_t}G_{t,kj}>0\right],\\
 \mathcal L_{\mathrm{util}}^{(t)}&=
 \frac1K\sum_{k=1}^K\operatorname{BCE}(u_{t,k},e_{t,k}^*),\\
 (k_t^*,j_t^*)&=\arg\max_{(k,j)\in\mathcal H_t}G_{t,kj},\\
 \mathcal L_{\mathrm{rank}}^{(t)}&=
 \operatorname{CE}([u_{t,1},\ldots,u_{t,K}],k_t^*).
\end{aligned}
\label{eq:utility-loss}
\end{equation}
Ranking is omitted when all legal gains are nonpositive. If $\mathcal U_t=\varnothing$, every proposal receives a stop target and decoded candidates are trained toward silence. At inference, the learned boundary is additionally constrained by Eq.~\eqref{eq:energy-floor}. Stopping thresholds and calibration details are specified in the supplementary material.

Writing $\mathcal Q=\{\mathrm{sep},\mathrm{own},\mathrm{cons},\mathrm{rel},\mathrm{util},\mathrm{rank}\}$, the nonterminal objective is
\begin{equation}
 \mathcal L=\sum_t\omega_t\sum_{q\in\mathcal Q}
 \lambda_q\mathcal L_q^{(t)},
 \label{eq:joint-objective}
\end{equation}
with terminal silence supervision on empty turns. Training unrolls the shared model through predicted residual states. The first transition follows the injectively matched pair with the largest detached gain. Later transitions follow the student's utility ordering, and a student-selected proposal advances only when its best legal gain is positive. Reference matching is used only to construct training targets and is unavailable at inference. The exact update of $\mathcal U_t$, committed-object states, detach points, and terminal cases is specified by the rollout pseudocode in the supplementary material.

\begin{table*}[t]
    \centering
    \small
    \setlength{\tabcolsep}{3.5pt}
    \begin{tabular}{lccccccc}
        \toprule
        Model & Obj. F1 $\uparrow$ & Cover. $\uparrow$ & Purity $\uparrow$ &
        Frag. $\downarrow$ & Dup. $\downarrow$ & Count MAE $\downarrow$ &
        mSI-SDRi $\uparrow$ \\
        \midrule
        TDCN++-MixIT
          & 0.120 & 0.087 & 0.434 & 0.004 & 0.003 & 1.728 & -1.255 \\
        MusicSlots-proxy
          & \NA & \NA & 0.359 & \NA & 0.020 & \second{1.298} & -7.937 \\
        USE-SS (autonomous)
          & 0.464 & 0.325 & \second{0.746} & 0.008 & 0.012 & 2.656 & \second{10.288} \\
        HTDemucs
          & 0.373 & 0.248 & 0.622 & 0.000 & 0.002 & 2.709 & 4.635 \\
        Open-Unmix
          & 0.396 & 0.264 & 0.700 & \second{0.000} & \second{0.000} & 2.656 & 6.121 \\
        Band-Split RNN
          & 0.370 & 0.245 & 0.669 & 0.004 & 0.002 & 2.695 & 7.040 \\
        BS-RoFormer
          & \second{0.633} & \second{0.499} & \best{0.823} & \best{0.000} & \best{0.000} & 2.305 & \best{14.639} \\
        LASS
          & 0.103 & 0.060 & 0.229 & 0.167 & 0.407 & \NA & -6.589 \\
        \midrule
        TriP
          & \best{0.848} & \best{0.896} & 0.687 & 0.076 & 0.037 & \best{0.750} & 3.550 \\
        \bottomrule
    \end{tabular}
    \caption{Operational object-set formation on the Slakh test set. Values are macro-averaged over scenes. Bold and underline denote the best and second-best values, respectively. Exact ties are ordered by Object F1. Fixed-stem and conditioned systems are capability references under their native output constraints. Uncertainty estimates are reported in the supplementary material.}
    \label{tab:object-formation}
\end{table*}

\begin{table*}[t]
    \centering
    \small
    \setlength{\tabcolsep}{3.5pt}
    \begin{tabular}{lccccccc}
        \toprule
        Variant & Obj. F1 $\uparrow$ & Cover. $\uparrow$ & Purity $\uparrow$ &
        Frag. $\downarrow$ & Dup. $\downarrow$ & Count MAE $\downarrow$ &
        mSI-SDRi $\uparrow$ \\
        \midrule
        Static initial-bank top-$k$
          & 0.334 & 0.910 & 0.661 & 0.736 & 0.792 & 7.500 & 2.55 \\
        Static-bank recursive scoring
          & 0.717 & 0.708 & \second{0.672} & \second{0.153} & \second{0.125} & \second{1.167} & 1.76 \\
        TriP w/o residual gain
          & 0.334 & 0.910 & 0.661 & 0.736 & 0.792 & 7.500 & 2.55 \\
        TriP w/o novelty
          & 0.369 & \second{0.972} & 0.431 & 0.771 & 0.792 & 7.500 & 3.27 \\
        TriP w/o selected context
          & \second{0.737} & \best{0.979} & 0.505 & 0.375 & 0.253 & 1.333 & \best{4.02} \\
        \midrule
        Full TriP
          & \best{0.848} & 0.896 & \best{0.687} & \best{0.076} & \best{0.037} & \best{0.750} & \second{3.55} \\
        \addlinespace
        \emph{Proposal-bank oracle}
          & 0.983 & 0.972 & 0.690 & 0.000 & 0.029 & 0.083 & 6.61 \\
        \bottomrule
    \end{tabular}
    \caption{Ablation of the commitment mechanism on Slakh. Bold and underline denote the best and second-best learned configurations, respectively. The proposal-bank oracle uses reference information and is excluded from learned-model ranking, it is shown only as an upper bound on candidate selection.}
    \label{tab:mechanism}
\end{table*}

% Experiments ======================================================================================
\section{Experiments}

We evaluate two claims. First, TriP should recover a compact, variable-cardinality object set rather than obtain high coverage through redundant outputs. Second, regenerating proposals from the updated residual should improve commitment over repeatedly selecting from a fixed initial bank.

\subsection{Experimental Setup}

\paragraph{Datasets.}
We train and evaluate the main object-set task on Slakh2100~\cite{manilow2019slakh}. Each active source is treated as one operational reference object, with low-activity excerpts removed before evaluation. Distinct sources remain separate even when they share an instrument identity. These references provide reproducible decomposition units without claiming to exhaust all perceptual notions of auditory objects. Dataset statistics, construction examples, and additional evaluations on MUSDB18-HQ~\cite{rafii2019musdb18hq} and the real-recording MoisesDB~\cite{pereira2023moisesdb} are reported in the supplementary material.

\paragraph{Baselines.}
TDCN++-MixIT~\cite{wisdom2020mixit}, a MusicSlots proxy~\cite{gha2023musicslots}, and autonomous USE-SS~\cite{wang2026use} provide query-free or object-centric comparisons. HTDemucs~\cite{rouard2023htdemucs}, Open-Unmix~\cite{stoter2019openunmix}, Band-Split RNN~\cite{luo2023bsrnn}, and BS-RoFormer~\cite{lu2024bsroformer} are fixed-stem capability references. LASS~\cite{liu2022lass} represents conditioned extraction. Because these systems impose different output constraints, we interpret them as capability references rather than as identical task formulations.

\paragraph{Metrics.}
Object F1 is the primary measure, using one-to-one Hungarian matching under a scale-sensitive score and a validation-selected acceptance threshold. Coverage measures how many references have at least one sufficiently accurate estimate. Purity measures how much of each prediction is attributable to its best reference. Fragmentation counts references split across multiple useful predictions, whereas duplication counts redundant predictions assigned to the same reference. Count MAE evaluates cardinality, and mSI-SDRi reports matched signal improvement over the original mixture. Metrics are macro-averaged over scenes. We always interpret coverage together with purity, fragmentation, duplication, and count error so that overproduction is not mistaken for successful individuation. Exact definitions and thresholds are provided in the supplementary material.

\paragraph{Implementation details.}
Audio is converted to mono at 44.1~kHz, and training uses 2.0-s clips. The time-frequency front end uses a 4096-point FFT, a 2048-sample analysis window, and a 512-sample hop. The proposal backbone has hidden dimension 64 and generates $K=12$ proposals per recursive turn. Each optimization step uses 256 sampled clips. Training is performed on one NVIDIA RTX PRO 5000 Blackwell GPU with 48~GB memory. Optimizer settings, random seeds, parameter counts, stopping thresholds, and inference caps are reported in the supplementary material.

\subsection{Variable-Cardinality Object-Set Formation}

Table~\ref{tab:object-formation} evaluates recovery of distinct operational references without relying on excessive output count. TriP obtains 0.848 Object F1, 0.896 coverage, and 0.750 Count MAE. Under the common scoring protocol, its Object F1 is higher than the displayed external capability references. Because their native output constraints and training objectives differ, the numerical gaps should be read as cross-paradigm context rather than controlled architectural superiority. The low count error indicates that high coverage is not obtained by simply emitting the full proposal bank.

Object-set accuracy and waveform fidelity remain distinct. TriP's purity of 0.687 and mSI-SDRi of 3.55~dB trail specialized high-fidelity fixed-stem references, so the result supports operational set formation rather than state-of-the-art waveform reconstruction. The supplementary material reports matched-quality distributions and qualitative audio cases to expose high-F1 but low-fidelity outcomes.

\subsection{Effect of Residual Re-Proposal on Object Commitment}

Table~\ref{tab:mechanism} compares fresh residual re-proposal with selection from a fixed initial bank. Static-bank recursive scoring updates utilities but retains its original hypotheses, whereas Full TriP regenerates representations and decoded candidates after each subtraction.

Re-proposal increases Object F1 from 0.717 to 0.848, reduces fragmentation from 0.153 to 0.076 and duplication from 0.125 to 0.037, and lowers Count MAE from 1.167 to 0.750. The accompanying mSI-SDRi gain from 1.76 to 3.55~dB shows that revising candidate content improves both set consistency and matched waveform quality.

The remaining ablations expose a trade-off between coverage, set structure, and fidelity. Static top-$k$ and removing residual gain obtain high coverage but only 0.334 Object F1. Static top-$k$ commits a predetermined number of candidates from the initial bank, whereas removing residual gain deprives Pick of the marginal-explanation signal used to reject low-value commitments. Both variants therefore tend to exhaust the output budget, leading to similarly high coverage but substantial overproduction. They were evaluated independently: their unrounded results differ slightly, although all seven metrics coincide at the precision displayed in Table~\ref{tab:mechanism}. Removing novelty or selected-object context further increases coverage at the expense of other metrics. The context-free variant attains 4.02~dB mSI-SDRi, above Full TriP's 3.55~dB, while substantially degrading object-set metrics. Finally, the proposal-bank oracle reaches 0.983 Object F1 and 0.083 Count MAE, indicating substantial headroom in learned commitment, whereas its 6.61~dB mSI-SDRi also reveals a remaining proposal-decoder fidelity ceiling.

\section{Conclusion}

We formalized pre-semantic auditory object individuation as variable-cardinality scene organization and introduced TriP. Perceive encodes the residual, Propose preserves alternatives, and Pick commits one decoded target before re-proposing. Under an evaluation that retains each active multitrack source as a distinct object, the results support residual re-proposal and committed-object context for object matching, cardinality, fragmentation, and duplication. Limitations include deterministic new/refine association, reliance on source boundaries supplied by multitrack recordings, and the oracle commitment gap, motivating better decoders and perceptually validated real-recording supervision.

\bigskip

\bibliography{aaai2027}

\end{document}